%% file: cyc3_paper.tex
\documentclass[11pt]{article}
\usepackage[margin=1in]{geometry}
\IfFileExists{lmodern.sty}{\usepackage[T1]{fontenc}\usepackage{lmodern}}{%
  \DeclareTextCommandDefault{\textasteriskcentered}{\ensuremath{*}}%
  \DeclareTextCommandDefault{\textbullet}{\ensuremath{\bullet}}}
\usepackage{amsmath,amssymb,amsthm}
\usepackage{booktabs}
\usepackage[hidelinks]{hyperref}

\newtheorem{theorem}{Theorem}
\newtheorem{proposition}[theorem]{Proposition}
\newtheorem{corollary}[theorem]{Corollary}
\newtheorem*{theoremA}{Theorem A}
\newtheorem*{theoremB}{Theorem B}
\newtheorem*{propositionC}{Proposition C}
\newtheorem*{maintheorem}{Main Theorem}
\newtheorem*{corollarymain}{Corollary}
\newtheorem*{propositionD}{Proposition D}
\newtheorem*{propositionE}{Report E}
\newtheorem*{propositionF}{Proposition F}
\theoremstyle{remark}


\IfFileExists{xcolor.sty}{\usepackage{xcolor}}{\providecommand{\textcolor}[2]{#2}}
\newif\ifdraftmarks \draftmarksfalse

\title{An instance of size 7 with no weakly stable matching\\
for three-sided matching with cyclic preferences\thanks{Versions 1.0 to 1.2 of this note were
posted on Zenodo under the title ``An instance of size 13 with no weakly stable matching for
three-sided matching with cyclic preferences''
(\url{https://doi.org/10.5281/zenodo.24654696}).}}
\author{Tohid Atashbar\thanks{International Monetary Fund. The views expressed in this paper are
those of the author and do not necessarily represent the views of the IMF, its Executive Board, or
IMF management.}}
\date{Version v2.0, 3 December 2026}
\hypersetup{pdfauthor={Tohid Atashbar},
  pdftitle={An instance of size 7 with no weakly stable matching for three-sided matching with cyclic preferences}}

\begin{document}
\maketitle

\ifdraftmarks
\begin{center}\fbox{\parbox{0.92\textwidth}{\small\textbf{Draft of version 2.0; not posted.}
\textcolor{blue}{Blue}: numbers and facts to be re-checked against the final verification package.
\textcolor{red}{\textbf{Red}}: open points. Both marks disappear in the version to be posted.}}
\end{center}
\fi

\begin{abstract}
In three-sided matching with cyclic preferences there are $n$ men, $n$ women and $n$ dogs; men
rank women, women rank dogs, dogs rank men, with complete strict lists. A matching into triples is
weakly stable if no man, woman and dog all strictly prefer each other to their partners. A weakly
stable matching exists whenever $n\le 5$; instances without one were known for sizes $90$ and $45$
(from a reduction of Lam and Plaxton), $24$ and $20$ (Lerner), and $14$ and $13$ (versions 1.0 to
1.2 of this note). We give an explicit instance of size $7$ with no weakly stable matching
(Table~\ref{tab:inst7}). Hence the least size for which such an instance exists is $6$ or $7$. By
a simple padding argument such instances then exist for every size from $7$ on; size $6$ is the
only size for which the existence of a weakly stable matching is open. The
instance was found by a counterexample-guided search over the instances in which nine lists begin
with the lists of the unsolvable instance of size $3$ with incomplete lists that is the core of
Lerner's construction. That each of its $25{,}401{,}600$ matchings has a blocking triple was
checked by exhaustive enumeration with four separately written programs, and by Boolean formulas
that several solvers find unsatisfiable, with refutations accepted by three checkers, one of
which is proved sound in Lean~4. This is a computation, not a formal proof: the statement about
the instance of size $7$ is not itself in Lean, and no system of tops is claimed for it. Every
deletion of one man, one woman and one dog from the instance gives an instance of size $6$ that
has a weakly stable matching. The earlier results are kept: an instance of
size $13$ and one of size $14$ for which the tops of the lists ($141$ of $507$ entries, $171$ of
$588$) already force the conclusion, both machine-checked in Lean~4. There is no proof that a
person can follow by hand. The results have not yet been peer reviewed.
\end{abstract}

\section{The problem and the result}

Knuth's Problem 11 asks: ``Can the stable-matching problem be generalized to three sets of
objects (for example men, women, and dogs)?'' (\cite{Knuth}, as quoted in the revised version of
\cite{Lerner20}). According to \cite{CEGQ}, the form with cyclic preferences studied here is from
Ng and Hirschberg \cite{NH}. The model is as follows. There are $n$ men, $n$ women and $n$ dogs.
Every man has a strict preference list of all women, every woman of all dogs, every dog of all
men. A \emph{matching} is a partition of the $3n$ agents into $n$ triples (man, woman, dog). A
triple $(m,w,d)$ \emph{blocks} a matching if $m$ prefers $w$ to the woman of his triple, $w$
prefers $d$ to the dog of her triple, and $d$ prefers $m$ to the man of its triple, all three
strictly. A matching without blocking triple is \emph{weakly stable}; this is the notion of
\cite[formula (1)]{Lerner20} (there called stable) and of \cite{LP,CEGQ}. The three agents of a
blocking triple necessarily lie in three different triples of the matching. (Under the more
demanding notion of strong stability, where a triple also blocks if some of its agents are merely
not worse off, the situation is different and is not our subject.)

Boros, Gurvich, Jaslar and Krasner proved that a weakly stable matching exists for $n\le 3$
\cite{BGJK}, and Eriksson, Sj\"ostrand and Strimling for $n=4$, conjecturing existence for all $n$
\cite{ESS} (both as reported in \cite{CEGQ,Lerner20}); Pashkovich and Poirrier proved it for $n=5$,
by a computation \cite{PP}. Lam and Plaxton
disproved the conjecture and showed that deciding existence is NP-complete \cite{LP}. As Lerner
explains \cite[p.~3]{Lerner20}, their reduction multiplies the size of an instance with
incomplete lists and no stable matching by $15$: applied to the instance of size $6$ of Bir\'o and
McDermid \cite{BM} it gives size $90$, and applied to the instance of size $3$ of \cite{LL} it
gives size $45$. Lerner reduced the size to $24$ and then to $20$ \cite[Theorems 1 and 2]{Lerner20}, by
hand, attaching gadgets to an instance with incomplete lists that has no stable matching \cite{LL};
the size-$24$ theorem appeared in \cite{Lerner24} and the size-$20$ theorem in the journal article
listed with \cite{Lerner20}, of which we read an author's revised version; Theorem~2, its figures
and the sentences quoted next are the same there. His paper states: ``the minimum size of 3DSM
with no stable matching is not less than 6 and not greater than 20. Its exact value is not known
yet'' \cite[Section 6]{Lerner20}. The revised version continues: ``Possibly, the construction,
which would allow us to build counterexamples of a small size, principally differs from that used
in this paper and in [12]'', where [12] is \cite{LP}.

Versions 1.0 to 1.2 of this note gave instances of sizes $14$ and $13$, obtained from the
construction of that paper by deleting agents and, for size $13$, by reordering ranks that the
construction leaves free; they are kept below (Sections~\ref{sec:earlier} to~\ref{sec:lean}). The
instance of size $7$ given here was obtained differently. It keeps one thing from that
construction, its core: nine of its lists begin with the lists of the unsolvable instance of
size $3$ with incomplete lists of \cite{LL}. None of the gadgets of the construction is used; the
other twelve agents and all lower ranks were chosen by a search (Section~\ref{sec:seven}). By a
simple padding argument (Proposition~F) instances without weakly stable matching then exist for
every size from $7$ on; size $6$ is the only size for which the existence of a weakly stable
matching is open.

\begin{maintheorem}[computer-assisted]
The instance $I_7$ of size $7$ printed in Table~\ref{tab:inst7} has no weakly stable matching.
\end{maintheorem}

An instance without weakly stable matching can be enlarged by one agent of each side:

\begin{propositionF}[padding]
Let $I$ be an instance of size $n$ with no weakly stable matching. Let $I^+$ be an instance of
size $n+1$ obtained from $I$ by adding a man $m^*$, a woman $w^*$ and a dog $d^*$ such that $m^*$
ranks $w^*$ first, $w^*$ ranks $d^*$ first and $d^*$ ranks $m^*$ first; every man of $I$ ranks
$w^*$ last, every woman of $I$ ranks $d^*$ last and every dog of $I$ ranks $m^*$ last; and the
agents of $I$ rank one another as in $I$. The other entries of the three new lists are arbitrary.
Then $I^+$ has no weakly stable matching.
\end{propositionF}

\begin{proof}
Call the agents of $I$ old and $m^*,w^*,d^*$ new. Let $M$ be a matching of $I^+$; we show that
some triple blocks it.

(a) The three new agents form a triple of $M$. Then the other triples of $M$ are a matching of
$I$, which has a blocking triple of old agents. In $M$ these three agents have the same partners,
and they rank the old agents as in $I$, so the triple blocks $M$.

(b) No two new agents are in a common triple of $M$. Then the woman of $m^*$, the dog of $w^*$ and
the man of $d^*$ are old, and each new agent strictly prefers its first choice to its partner; so
$(m^*,w^*,d^*)$ blocks $M$.

(c) Otherwise exactly two new agents share a triple of $M$, and the third is in another triple.
Suppose first that $m^*$ and $w^*$ share a triple $(m^*,w^*,d)$; then $d$ is old, and $d^*$ is in
a triple $(m,w,d^*)$ with $m$ and $w$ old. Replace these two triples by the one triple $(m,w,d)$
and keep the other triples of $M$: this is a matching $M'$ of $I$, so some triple $(a,b,c)$ of old
agents blocks $M'$. Compare $M$ with $M'$. Every old man has the same woman in both. Every old
woman has the same dog in both, except $w$, whose dog in $M$ is $d^*$, her last choice. Every old
dog has the same man in both, except $d$, whose man in $M$ is $m^*$, its last choice. An agent
whose partner is its last choice strictly prefers every other agent to it. Hence each of $a$, $b$,
$c$, which strictly prefers the agent offered by the triple to its partner in $M'$, also strictly
prefers it to its partner in $M$, and $(a,b,c)$ blocks $M$. The two remaining cases are the same
with the sides rotated. If $w^*$ and $d^*$ share a triple $(m,w^*,d^*)$ and $m^*$ is in
$(m^*,w,d)$, or if $d^*$ and $m^*$ share a triple $(m^*,w,d^*)$ and $w^*$ is in $(m,w^*,d)$,
replace the two triples by $(m,w,d)$; again every old agent has in $M$ the partner it has in $M'$
or a new agent that it ranks last.
\end{proof}

The argument is elementary. Boros, Gurvich, Jaslar and Krasner extend an instance in the same way, by
three agents who rank each other first and are ranked last by all others, for lexicographically cyclic
preferences \cite[Lemma~3]{BGJK}; there the new triple blocks every matching that does not contain it, which
is not so here, hence case (c). For the model studied here we did not find the statement in the works we
read; it may well be known.
It is not machine-checked. As a check by computation, made in the separate reading described in
Section~\ref{sec:seven}: $I_7$ padded once in this way has no weakly stable matching according to
a search over all its matchings and to four solvers, and $I_7$ padded twice has none according to
four solvers.

With the results for $n\le5$ quoted above, the Main Theorem and Proposition~F give:

\begin{corollarymain}
(a) The least $n$ for which some instance of size $n$ has no weakly stable matching is $6$ or $7$.
(b) For every $n\ge 7$ there is an instance of size $n$ with no weakly stable matching. So $n=6$
is the only size for which it is open whether every instance has a weakly stable matching.
\end{corollarymain}

\begin{propositionD}[computer-assisted; further facts about $I_7$]
(a) $I_7$ has $(7!)^2=25{,}401{,}600$ matchings. Each has at least one blocking triple, and
$4334$ of them have exactly one.
(b) For each of the $7^3=343$ choices of a man, a woman and a dog, the instance of size $6$
obtained from $I_7$ by deleting these three agents, all lists keeping their order, has a weakly
stable matching.
(c) The lists of the men $0,1,2$, the women $0,1,2$ and the dogs $0,1,2$ of
Table~\ref{tab:inst7} begin with the entries printed before the bar, $16$ entries in all, and
these nine beginnings are, after a renaming of the agents, the lists of the core of Lerner's
construction (Section~\ref{sec:seven}).
This is the only core at the top of the lists of $I_7$: among the $35^3=42{,}875$ choices of
three men, three women and three dogs, these nine agents are the only ones for which some
beginnings of their lists, containing only agents of the choice, form an instance with incomplete
lists that has no weakly stable matching.
\end{propositionD}

For size $6$ we have, beyond Proposition~D(b), only the report of a computation; it is not among
the claims of this note.

\begin{propositionE}[a computation, not a claim; size $6$]
Let $I$ be an instance of size $6$ in which, for some three men, three women and three dogs, the
lists of these nine agents begin with their lists in an instance of size $3$ with incomplete
lists that has no weakly stable matching. According to a computation with one solver, $I$ has a
weakly stable matching. A second formulation, given to another version of the same solver, has
confirmed all $24$ cases; for $23$ of them a refutation was accepted by a checker.
\end{propositionE}

The problem with incomplete lists is recalled in Section~\ref{sec:seven}. Report~E concerns, at
size $6$, the instances with a core at the top; $I_7$, Lerner's instances of sizes $24$ and $20$
and the printed instances of sizes $13$ and $14$ are of this kind at their sizes. Even if it is confirmed, it does not decide size
$6$: an instance of size $6$ without weakly stable matching, if there is one, would have no
unsolvable instance of size $3$ at the top of nine of its lists, and nothing is shown here about
such instances.

\paragraph{Status of the new statements.} Proposition~F has the proof printed above; it is not
machine-checked. The Main Theorem is a computation, not a formal proof.
It rests on exhaustive enumerations of all matchings of $I_7$, each matching tested against the
definition, made by four separately written programs, and on Boolean formulas found unsatisfiable
by several solvers, with refutations accepted by three checkers, one of them a checker from the
standard library of Lean~4 that is proved sound there (Section~\ref{sec:seven}). Proposition~D(a)
rests on the same enumerations; the number $4334$ comes from one of them, a separate
reading. Proposition~D(b) rests on $343$ explicit matchings, each checked directly from the
definition, and on a separate count in the separate reading. Proposition~D(c) is a comparison
of lists and, for its last sentence, an enumeration made in the separate reading. Report~E
rests on the answers of one solver; a second formulation confirms all $24$ of its cases and a
refutation was checked for $23$ of them. None of the new statements is a theorem checked by the Lean
kernel. All programs were written with the same AI system (see the section on how this work was
carried out) and may share blind spots. None of this has been peer reviewed.

\section{The instance of size 7}\label{sec:seven}

\begin{table}[!htbp]
\centering
{\footnotesize\ttfamily
\input{instance_table_n7}
}
\caption{The instance $I_7$. Agents of each side are numbered from $0$; lists are best first. For
the nine agents $0,1,2$ of each side, the entries before the bar are the lists of the core, and
the second column gives the name of the agent in the core of Lerner's construction
\cite{Lerner20}, whose agents are numbered $0,\dots,8$ (under this renaming the sides are
rotated: the men of the table are the agents $2,5,8$ of the core, the women $0,3,6$ and the dogs
$7,4,1$); $f3,\dots,f6$ are the agents outside the core. The bar does not mark
a system of tops in the sense of Theorems~B and~\ref{thm:struct}: no such statement is made for
$I_7$.}\label{tab:inst7}
\end{table}

\paragraph{The core.} In the problem with incomplete lists an agent lists only some agents of the
next side; a matching is a set of disjoint triples $(m,w,d)$ in which each agent is on the list of
the previous one, and agents may stay unmatched, which they like less than any agent on their
list; a triple blocks if each of its three agents strictly prefers the agent offered by the triple
to its present state. Lerner and Lerner \cite{LL} gave instances of size $3$ of this problem with
no weakly stable matching. One of them, with $16$ list entries on three agents of each side, is
the \emph{core} of Lerner's construction \cite{Lerner20}: in his instances of sizes $24$ and $20$
the lists of nine agents begin with their core lists and continue with agents of the gadgets. We
say that an instance \emph{has a core at the top} if, for some three men, three women and three
dogs, the lists of these nine agents begin with their lists in an unsolvable instance of size $3$
with incomplete lists. The printed instances of sizes $13$ and $14$ of the later sections have Lerner's
core at the top as well. $I_7$ has it too (Proposition~D(c)): this was imposed in the
search. The remaining $131$ of its $147$ list entries came out of the search.

\paragraph{What we can and cannot say about $I_7$.} We do not know a structural reason why $I_7$
has no weakly stable matching. It is close to having one: the matching in which the men
$0,\dots,6$ have the women $2,1,0,4,3,5,6$ and the women $0,\dots,6$ have the dogs
$0,1,2,3,5,4,6$ has exactly one blocking triple, (man $0$, woman $4$, dog $3$). The men $3$ and
$4$ have the same list; exchanging them is not a symmetry, and the instance has no symmetry at
all: no renaming of the agents within the sides other than the identity, and none combined with a
rotation of the sides, maps it to itself. There is no triple in which each agent is the first
choice of the previous one. The twelve agents outside the core do not form gadgets attached to
single core agents as in Lerner's construction. The $16$ core entries alone do not force the
conclusion: exchanging two adjacent entries in the list of man $3$ or of man $4$, at any of the
six positions, leaves all core lists as they are and gives an instance with a weakly stable
matching. More generally, of the $126$ instances obtained from $I_7$ by exchanging two adjacent
entries of one list, $91$ have a weakly stable matching and $35$ have none; almost all of the
$35$ are exchanges low in a list or in the lists of man $6$, woman $6$ and dog $6$. (These counts
are from the separate reading described below.) So some entries of $I_7$ are free, but which
entries are needed was not computed, and no system of tops is claimed.

\paragraph{How it was found.} The search was written to examine the instances that have a core at
the top, first for size $6$ (Report~E) and then for size $7$ with Lerner's core, in the
expectation that all of them would turn out to have weakly stable matchings. For size $7$ it
ended instead with $I_7$. It works as follows. One formula describes all instances of size $n$
whose nine core lists begin as prescribed (a variable for each agent and each pair of agents of
the next side says which of the two is ranked higher, with transitivity). A solver proposes such
an instance; a second formula returns weakly stable
matchings of it; for each of them the condition ``this matching has a blocking triple'' is added
to the first formula; and so on. If the first formula becomes unsatisfiable, every instance of
the class has one of the recorded matchings as a weakly stable matching; if a proposed instance
has no weakly stable matching, the search stops with it. To shorten the search, the agents
outside the core were renamed so that the four other women are in the order of their first
choices and then the four other men in the order of theirs; this loses no instance up to
renaming. The search is a heuristic and plays no role in the correctness of the Main Theorem,
which is checked directly on the printed lists. The search program is not part of the package.

\paragraph{How the Main Theorem is verified.} All checks start from the $21$ printed lists. The
files and programs named here are in the folder for size $7$ of the accompanying package, whose
\texttt{README} gives one command per check, with the saved outputs: that folder contains every
program and every output named in this paragraph and its list. The checks were made with
four separately written programs or groups of programs: the checker written with the search; the
programs of the package of versions 1.0 to 1.2, used unchanged; a separate exhaustive check; and
a separate reading, made without opening the other programs, which has three methods of its
own and four solvers. All were written with the same AI system. Together they are a computation,
not a formal proof.
\begin{itemize}
\item \emph{Enumeration.} The plain program of the package of versions 1.0 to 1.2
(\texttt{brute.py}, unchanged) goes through all $25{,}401{,}600$ pairs of a bijection from men to
women and a bijection from women to dogs and tests each of the $343$ triples by three strict
comparisons: no matching is without blocking triple. This check rests on the definition only.
The checker written with the search and the separate exhaustive check do the same with their own
code and find the same. The separate reading enumerates all matchings without pruning and
gives the full distribution: no matching has no blocking triple, $4334$ have exactly one,
$16{,}843$ have two, and the largest number is $121$. It also runs a search with pruning, which
builds a matching triple by triple and abandons it as soon as three placed agents block, from
each of the three sides, and again from the men's side in an uncompiled form: no weakly stable
matching, and $4334$
matchings with exactly one blocking triple from each side.
\item \emph{Formulas.} The formula $F(I_7)$ of Section~\ref{sec:enc} has $294$ variables and
$1757$ clauses and is unsatisfiable according to CaDiCaL~1.5.3, Glucose~4.1 and MiniSat~2.2, so
$I_7$ has no weakly stable matching by Proposition~\ref{prop:F}. Two refutations of it are in the
package. One, written by CaDiCaL~2.1.2 in the LRAT format ($1011$ steps), is accepted by the LRAT
checker of the standard library of Lean~4, which is proved sound in Lean; the checker was run as
a compiled program on the files, so this is not a theorem about $I_7$ checked by the Lean
kernel, and the small program that reads the formula file is new and unverified. The same
refutation cut to its first $300$ lines is rejected. The other, written by Glucose in the DRAT
format ($1196$ clauses), is accepted by the checker of Section~\ref{sec:ver}. The second of the
separately written programs of Section~\ref{sec:ver}, unchanged, reports no weakly stable
matching with its own formula ($147$ variables, $1610$ clauses), the same three solvers and Z3,
and its own checker accepts a refutation of $763$ clauses. The separate reading uses a third
formula ($147$ variables, $10{,}250$ clauses), unsatisfiable according to four solvers (the three
above and Lingeling); these last answers were not passed through a checker. The standard checker
drat-trim was not run.
\item \emph{Deletions (Proposition~D(b)).} The package contains, for each of the $343$ deletions,
a weakly stable matching of the smaller instance; a program without solver checks each against
the definition, and rejects a corrupted one. In the separate reading the weakly stable
matchings of the $343$ smaller instances were counted: between $138$ and $1206$.
\item \emph{The core (Proposition~D(c)).} In the separate reading, every choice of three men,
three women and three dogs ($42{,}875$) and every way of cutting their lists to beginnings that
contain only chosen agents ($3{,}172{,}396$ instances with incomplete lists) was tested. Exactly
one choice gives unsolvable ones: the agents $0,1,2$ of each side, with the $16$ entries of
Table~\ref{tab:inst7} (and one longer cut of the same lists). Exactly one renaming, with a
rotation of the sides, carries these lists onto Lerner's core, as recorded from the figures of
\cite{Lerner20}; cutting the last entry of any one of the nine lists gives an instance with a
weakly stable matching. So $I_7$ does not contain two disjoint cores.
\item \emph{Controls, from the separate reading.} On $60$ pseudo-random instances of size $7$
its methods agree with each other, and every one of these instances has weakly stable matchings
(at least $2532$). The $126$ exchanges of adjacent entries are reported above. The numbers of
$I_7$ read in another way (lists read worst first, lists read as ranks, or the three sides in
the opposite direction) give instances with weakly stable matchings: the statement is for the
reading of Table~\ref{tab:inst7}.
\end{itemize}

\paragraph{On Report~E.} Given an instance of size $3$ with incomplete lists and no weakly stable
matching, cut off last entries of its lists for as long as the instance stays unsolvable. The
result is a minimal one: cutting the last entry of any one of its lists gives an instance with a
weakly stable matching. The lists of the given instance begin with those of the minimal one, so
only minimal instances have to be considered. A computation finds $24$ of them up to renaming of the agents within the sides and
rotation of the sides, Lerner's core being one. For each, the search described above ended with
its first formula unsatisfiable according to one solver (CaDiCaL). A second program, with its own
formulation, has confirmed this for Lerner's core with another solver (Glucose) and for all
$24$ cases with another version of CaDiCaL (2.1.2). For $23$ of the $24$ cases a refutation of the
first formula in the LRAT format was accepted by the checker of Lean's standard library, run as a
compiled program. The classification into $24$ cases was not compared with any
published list, and the files of this computation are not in the package. This is why it is
reported and not claimed.

\section{Earlier results: instances of sizes 13 and 14}\label{sec:earlier}

The statements of this section are those of versions 1.0 to 1.2, unchanged and with their names
and numbers. They concern instances obtained from Lerner's construction by deleting agents.

\begin{theoremA}[computer-assisted]
The instance $I_{13}$ of size $13$ printed in Table~\ref{tab:inst13} has no weakly stable matching.
\end{theoremA}

\begin{theoremB}[computer-assisted]
In Table~\ref{tab:inst13} every list is divided by a bar into a top and a rest; the tops contain
$141$ of the $507$ entries. Every instance of size $13$ in which each list begins with the
printed top, the remaining agents of the next side following in any order, has no weakly stable
matching.
\end{theoremB}

Theorem~A is the case of Theorem~B in which the rest of each list is as printed. The same two
statements hold for an instance of size $14$:

\begin{theorem}[computer-assisted]\label{thm:inst}
The instance $I_{14}$ of size $14$ printed in Table~\ref{tab:inst} has no weakly stable matching.
\end{theorem}

\begin{theorem}[computer-assisted]\label{thm:struct}
In Table~\ref{tab:inst} every list is divided by a bar into a top and a rest; the tops contain
$171$ of the $588$ entries. Every instance of size $14$ in which each list begins with the
printed top, the remaining agents of the next side following in any order, has no weakly stable
matching.
\end{theorem}

Theorem~A, together with the results for $n\le5$ quoted above, gave the bound of versions 1.0
to 1.2, which the Main Theorem now improves:

\begin{corollary}
The least $n$ for which some instance of size $n$ has no weakly stable matching satisfies
$6\le n\le 13$.
\end{corollary}

\begin{proposition}[computer-assisted]\label{prop:chain}
There are instances $I_{19},I_{18},\dots,I_{15}$ of sizes $19,\dots,15$ with no weakly stable
matching such that, for $15\le k\le 19$, $I_{k-1}$ is obtained from $I_k$ by deleting one man, one
woman and one dog, all lists keeping their order.
\end{proposition}

\begin{proposition}[local minimality; explicit witnesses]\label{prop:min}
(a) For each of the $14^3=2744$ choices of a man, a woman and a dog, the instance of size $13$
obtained from $I_{14}$ by deleting these three agents has a weakly stable matching. (b) For each of
the $41$ lists of Table~\ref{tab:inst} with a nonempty top, if the last entry of that top is moved
to the rest, some instance beginning with the new tops has a weakly stable matching.
(c) For each of the $13^3=2197$ choices of a man, a woman and a dog, the instance of size $12$
obtained from $I_{13}$ by deleting these three agents has a weakly stable matching. (d) For each of
the $39$ lists of Table~\ref{tab:inst13}, if the last entry of its top is moved to the rest, some
instance beginning with the new tops has a weakly stable matching.
\end{proposition}

\paragraph{How $I_{13}$ is related to $I_{14}$.} $I_{13}$ is not obtained from $I_{14}$: by
Proposition~\ref{prop:min}(a) no deletion from $I_{14}$ gives an instance without weakly stable
matching, and $I_{13}$ contains an agent (the dog named $c7$ in Table~\ref{tab:inst13}) that
$I_{14}$ does not contain. It comes from a second instance of size $14$:

\begin{propositionC}[computer-assisted; the origin of $I_{13}$]
There is an instance $J_{14}$ of size $14$ with no weakly stable matching, different from $I_{14}$
and not isomorphic to it, that is also obtained from $I_{15}$ by deleting one man, one woman and
one dog, all lists keeping their order. The agents of $I_{13}$ are those of $J_{14}$
without one man, one woman and one dog. Of the $39$ lists of $I_{13}$, $30$ are the lists of
$J_{14}$ with the deleted agent taken out, and $9$ differ from them, only in the order of the entries below the inherited top (the top
prescribed by Lerner's construction; see Section~\ref{sec:inst}). For each of the $2744$ choices of a man, a woman and a dog, the instance obtained from
$J_{14}$ by deleting these three agents, all lists keeping their order, has a weakly stable
matching.
\end{propositionC}

So $I_{13}$ is the result of a deletion \emph{and} a reordering of ranks that Lerner's construction
leaves free. In this search no chain of deletions alone leads to an instance of size $13$: every
deletion from $I_{14}$ and from $J_{14}$ gives an instance with a weakly stable matching, and
according to the solver the same holds for the twelve other instances of size $14$ that the
search reached (Section~\ref{sec:found}). In Lerner's names (Section~\ref{sec:inst}), $I_{14}$ and $J_{14}$ are $I_{15}$
without the man $e36$, the woman $e7$ and one dog: $c7$ for $I_{14}$, $e58$ for $J_{14}$.

Proposition~\ref{prop:min} says that $I_{14}$ and $I_{13}$ cannot be made smaller by deleting
agents and that no single top of Theorems~B and~\ref{thm:struct} can be shortened. It does not say
more. It does not exclude instances of size $12$ or less without weakly stable matching (the
Main Theorem gives one of size $7$), nor
instances of size $13$ or $14$ with fewer prescribed entries; deleting agents and then changing
lists is not covered by it (this is how $I_{13}$ was obtained), and neither is any instance
unrelated to these. Deletion is not monotone: of the $15^3=3375$ instances obtained from $I_{15}$
by deleting one agent of each side, $3367$ have a weakly stable matching (explicit matchings,
checked from the definition), and for eight, pairwise non-isomorphic, of which $I_{14}$ and
$J_{14}$ are two, three solvers find none.

\paragraph{Status of the statements of this section.} Theorems~A, B, \ref{thm:inst} and \ref{thm:struct},
Proposition~\ref{prop:chain} and the first part of Proposition~C are certified by exact Boolean
computation with checked refutations (Sections~\ref{sec:enc} and \ref{sec:ver}) and were reproduced
by separately written programs, to the extent stated in Section~\ref{sec:ver}.
Proposition~\ref{prop:min} and the last sentence of Proposition~C rest on explicit matchings, each
checked directly from the definition; the comparison of lists in Proposition~C is made by a program
without solver. Theorems~A, B, \ref{thm:inst} and \ref{thm:struct} are in addition machine-checked
in Lean~4 (checked by the kernel, no \texttt{native\_decide}, axioms \texttt{propext},
\texttt{Classical.choice}, \texttt{Quot.sound}); for both sizes the
statement files were audited against the definition and the build was repeated from a clean copy
by a separate AI-assisted check (Section~\ref{sec:lean}, with the limits of these checks).
Propositions~\ref{prop:chain}, \ref{prop:min} and~C are not in Lean. None of this has been peer
reviewed, and there is no proof by cases for a human reader.

\section{The instances of sizes 13 and 14}\label{sec:inst}

\begin{table}[!htbp]
\centering
{\footnotesize\ttfamily
\input{instance_table_n13}
}
\caption{The instance $I_{13}$. Agents of each side are numbered from $0$; lists are best first.
The second column gives the name of the agent in Lerner's construction \cite{Lerner20}: $0,\dots,8$
are the agents of his core, and a letter followed by digits is an agent of the gadget attached to
the core agent(s) with these digits. The entries before the bar are the tops of
Theorem~B.}\label{tab:inst13}
\end{table}

\begin{table}[!htbp]
\centering
{\footnotesize\ttfamily
\input{instance_table}
}
\caption{The instance $I_{14}$, in the same notation. The entries before the bar are the tops of
Theorem~\ref{thm:struct}.}\label{tab:inst}
\end{table}

Lerner's instance of size $20$ consists of a core of nine agents (three of each side), whose
mutual ranks form an instance with incomplete lists and no stable matching, and of seven gadgets:
a gadget of seven agents attached to each of the core agents $0,1,2,4,7$ and a gadget of eight
agents shared by the core agents $3,6$ and another shared by $5,8$ \cite[Theorem 2]{Lerner20}. Each
agent has a prescribed top of its list; the ranks below it are arbitrary. When agents are deleted,
we call the prescribed top of a remaining agent, with the deleted agents taken out, its
\emph{inherited top}.

\paragraph{Size 14.} $I_{14}$ keeps all nine core agents, with their core lists at the top followed by those of their
gadget entries that remain, as in Lerner's construction. Of the gadgets it keeps: all seven agents of the
gadgets on $1$ and on $2$; four of seven on $0$ and on $4$; one of seven on $7$; four of eight of
the gadget on $(3,6)$; six of eight of the gadget on $(5,8)$. Below the inherited tops, the lists
of $I_{14}$ rank the remaining agents in one common order
(decreasing index). Of the $42$ tops of Theorem~\ref{thm:struct}, $19$ are exactly the inherited
ones (among them those of seven of the nine core agents); $20$ are longer and reach into this
common order (among them those of the core agents $7$ and $8$, woman $2$ and dog $2$ of the table);
and $3$ are shorter: woman $7$ and dog $3$ need only the first entry of their inherited top, and
man $3$ needs nothing.

\paragraph{Size 13.} $I_{13}$ also keeps all nine core agents. Of the gadgets it keeps: all seven
agents of the gadgets on $1$ and on $2$; three of seven on $0$ and on $4$; two of seven on $7$;
four of eight of the gadget on $(3,6)$ and four of eight of the gadget on $(5,8)$. Every list
begins with its inherited top. Below it, $30$ lists rank the remaining agents by decreasing index,
as in $I_{14}$; the other nine (men $0,3,4,5,6$, women $2,3$, dogs $5,10$ of the table) do not:
their order below the inherited top was chosen by the search of Section~\ref{sec:found}. Of the $39$ tops of
Theorem~B, $20$ are exactly the inherited ones, $18$ are longer, and one is shorter: man $3$ needs
only the first entry of its inherited top. No top is empty.

Lerner's proof uses two lemmas saying that a core agent with a complete gadget behaves as if its
list were incomplete. With incomplete gadgets these lemmas do not apply as stated, and we have no
replacement: we do not know a structural reason why $I_{14}$ or $I_{13}$ has no weakly stable
matching. Each is close to having one: there is a matching with exactly one blocking triple (given
in the package for both).

\paragraph{Two further instances of size 13.} The search of Section~\ref{sec:found} produced two more instances
of size $13$ with no weakly stable matching, in the same way as $I_{13}$ (a deletion and a
reordering below the inherited tops): one from $J_{14}$ again, by another deletion, and one
from another of the eight deletions from $I_{15}$ mentioned after
Proposition~\ref{prop:min}. They are not isomorphic to $I_{13}$ or to each other: for each pair,
an exact test over all renamings of the agents within the sides combined with the three cyclic
rotations of the sides finds no isomorphism (with complete lists an isomorphism is determined by
the image of one man, so there are $39$ candidate maps for each pair). They are not unrelated: the
three come from the same search and share lists.
They are in the package (folder \texttt{verification/further}), with the instance of size $14$
from which the second of them comes, and are certified in the same way as $I_{13}$: three solvers, a checked refutation,
and for each of their $2197$ deletions of one agent of each side a weakly stable matching of the
smaller instance, checked from the definition. They are not printed here, are not
in Lean, and no system of tops was computed for them.

\section{How the instances of sizes 13 to 19 were found}\label{sec:found}

We rebuilt Lerner's structure of size $20$ from the figures of \cite{Lerner20}. The rebuild is
ours; it was not compared with files of the author, and Theorems~A, B, \ref{thm:inst} and
\ref{thm:struct} do not depend on it, since they are checked directly on the printed lists. (As a
control, the formula of Proposition~\ref{prop:G} for the rebuilt structure, which prescribes $147$
of $1200$ entries, is unsatisfiable according to three solvers, in agreement with Lerner's
theorem.)

Step 1. One agent of each side was deleted from the structure, the prescribed tops being kept; a
solver proposed an order for the free ranks, a second formula returned the weakly stable matchings
of the resulting instance, these were added as constraints, and so on. In $86$ deletions tried,
$23$ gave an instance of size $19$ with no weakly stable matching, $14$ of them at the first
order proposed; the other $63$ runs were stopped at a limit of $40$ rounds and establish nothing.

Step 2. Starting from one of these instances, one agent of each side was deleted and the smaller
complete instance tested, depth first. A chain $19\to18\to17\to16\to15\to14$ was found within
minutes. All $2744$ deletions from $I_{14}$ give a weakly stable matching
(Proposition~\ref{prop:min}); $25$ further attempts in which the free ranks were refilled after a
deletion were stopped at the same limit.

Step 3. The tops of Theorem~\ref{thm:struct} were obtained from $I_{14}$ by shortening one list
top at a time, as long as a formula with the meaning of $G(T)$ in Proposition~\ref{prop:G} stayed
unsatisfiable, in one pseudo-random order of the agents. The result depends on that order; it is locally minimal
(Proposition~\ref{prop:min}(b)), not shown to be smallest.

Step 4. The descent of Step 2 kept every instance without weakly stable matching that it met and
went on with them: the seven other instances of size $14$ obtained from $I_{15}$, one of which is
$J_{14}$, then another
instance of size $15$ obtained from $I_{16}$, and nine instances of size $14$ obtained from
it ($2055$ of its $3375$ deletions were tested). Two of these nine are $J_{14}$ again: one with the same six agents deleted from $I_{16}$ in
another order, and one in which the man $a4$ is kept in place of $b4$, the lists being the same
entry by entry. Another of the nine has, in the same way, the same lists as one of the instances
obtained from $I_{15}$. The search did not notice this. So $17$ instances of size $14$ were
stored; they are $14$ different instances ($J_{14}$ three times, one other twice), and these $14$
are pairwise non-isomorphic. For each of the $17$ all $2744$ deletions were tested, and
none gave an
instance without weakly stable matching (solver answers; with matchings checked from the
definition for $I_{14}$ and $J_{14}$ only). Then, as for $I_{14}$, up to $25$ deletions were tried
again as in Step 1: the three agents are deleted, the inherited tops are kept, and the order of the
other ranks is left to the solver. On the fifteen stored instances of size $14$ treated first, among them $I_{14}$ and, twice, $J_{14}$, this gave
nothing ($375$ attempts: $368$ stopped at the limit of $40$ rounds; in $7$ the search showed that
every order of the free ranks gives an instance with a weakly stable matching). On the sixteenth,
which is $J_{14}$ stored the third time and tried with another pseudo-random choice of
deletions, the seventeenth
attempt, the deletion of the man $t4$, the woman $t58$ and the dog $b0$,
gave $I_{13}$ at round $20$.

Step 5. A search aimed at size $12$ was then run for about eight hours on one processor core,
with the step just described (delete one agent of each side, keep the inherited tops, at most $40$
rounds), applied in turn to the instances of size $13$ and of size $14$ at hand. From the $17$
stored instances of size $14$ ($J_{14}$ three times, one other twice): $620$ attempts, of which $2$ gave the two further instances of size $13$ of
Section~\ref{sec:inst}, $598$ were stopped at the limit, and in $20$ every order of the free ranks was
excluded. From the three instances of size $13$: $1241$ attempts ($414$, $414$ and $413$ different
deletions of the $2197$ possible for each), of which none gave an instance of size $12$ without
weakly stable matching, $1218$ were stopped at the limit, and in $23$ every order of the free
ranks was excluded; $25$ earlier attempts on $I_{13}$ were also stopped at the limit. A run stopped
at the limit establishes nothing. The search therefore says nothing about size $12$, beyond the
$23$ excluded cases and Proposition~\ref{prop:min}(c).

Step 6. The tops of Theorem~B were obtained from $I_{13}$ by shortening one list after the other
(men, women, dogs, in the order of the table), each to the shortest beginning for which a solver
still found unsatisfiable the formula used in the Lean development (Section~\ref{sec:lean}; it has
the meaning of the reduced system of Proposition~\ref{prop:red}). The result depends on that
order; it is locally minimal (Proposition~\ref{prop:min}(d)), not shown to be smallest. These tops
are the outcome of this procedure; they are not the tops of Lerner's construction (Section~\ref{sec:inst}
compares the two).

The search is a heuristic and plays no role in the correctness of the statements. The search
programs of this section are not part of the package; logs of Steps 1, 2, 4 and 5, saved from the runs, are in its
folder \texttt{verification/outputs}.

\section{The formulas}\label{sec:enc}

Sides are numbered $0$ (men), $1$ (women), $2$ (dogs); side $s$ ranks side $s+1$ modulo $3$.

\paragraph{Formula $F(I)$ for a complete instance $I$.} Variables: $x^s_{ij}$ (agent $i$ of side
$s$ is matched to agent $j$ of the next side) and $g^s_{ij}$, for $s\in\{0,1,2\}$ and
$i,j\in\{0,\dots,n-1\}$. Clauses:
\begin{itemize}
\item[(P)] for each $s$, the matrix $(x^s_{ij})$ is a permutation matrix: every row and every
column contains at least one true entry and no two;
\item[(C)] $\lnot x^0_{mw}\lor\lnot x^1_{wd}\lor x^2_{dm}$ for all $m,w,d$;
\item[(G)] $\lnot g^s_{ij}\lor\bigvee\{x^s_{ij'} : j'=j \text{ or } i \text{ ranks } j'
\text{ above } j\}$ for all $s,i,j$;
\item[(B)] $g^0_{mw}\lor g^1_{wd}\lor g^2_{dm}$ for all $m,w,d$.
\end{itemize}

\begin{proposition}\label{prop:F}
$F(I)$ is satisfiable if and only if $I$ has a weakly stable matching.
\end{proposition}

\begin{proof}
Let $M$ be a weakly stable matching. Put $x^0_{mw}$, $x^1_{wd}$, $x^2_{dm}$ true exactly when
$(m,w)$, $(w,d)$, $(d,m)$ lie in a common triple of $M$, and $g^s_{ij}$ true exactly when the
partner of $i$ is $j$ or is ranked by $i$ above $j$. Then (P), (C) and (G) hold. If (B) failed for
$(m,w,d)$, each of $m$, $w$, $d$ would rank the agent offered by the triple strictly above its
partner, and the triple would block $M$.

Conversely, take a satisfying assignment. By (P) the matrices are permutations $\sigma$ from men
to women, $\tau$ from women to dogs and $\rho$ from dogs to men. By (C), $\rho(\tau(\sigma(m)))=m$
for every $m$, so the triples $(m,\sigma(m),\tau(\sigma(m)))$ form a matching $M$ in which the man
of dog $d$ is $\rho(d)$. Let $(m,w,d)$ be any triple. By (B) one of $g^0_{mw}$, $g^1_{wd}$,
$g^2_{dm}$ is true, say the first (the other cases are the same). By (G), $\sigma(m)$ is $w$ or is
ranked by $m$ above $w$, so $m$ does not strictly prefer $w$ to his partner and the triple does not
block. Hence $M$ is weakly stable.
\end{proof}

\paragraph{Formula $G(T)$ for a system of tops $T$.} $T$ gives each agent a list of distinct
agents of the next side (possibly empty). A \emph{completion} of $T$ is an instance in which each
list begins with the given top. Variables: those of $F$; for each agent $i$ of side $s$ and each
pair $a<b$ of agents of the next side, $o^{s}_{i,ab}$ (``$i$ ranks $a$ above $b$''; for $a>b$ we
read $o^s_{i,ab}$ as $\lnot o^s_{i,ba}$); and $y^s_{i,uw}$ for $u\ne w$. Clauses: (P), (C), (B) as
before, and
\begin{itemize}
\item[(O)] for all $a<b<c$: $\lnot o_{i,ab}\lor\lnot o_{i,bc}\lor o_{i,ac}$ and
$o_{i,ab}\lor o_{i,bc}\lor\lnot o_{i,ac}$;
\item[(T)] the unit clause $o_{i,ab}$ whenever $a$ is in the top of $i$ and $b$ is later in the
top or outside it;
\item[(G$'$)] $\lnot g_{iu}\lor x_{iu}\lor\bigvee_{w\ne u}y_{i,uw}$, together with
$\lnot y_{i,uw}\lor x_{iw}$ and $\lnot y_{i,uw}\lor o_{i,wu}$
\end{itemize}
(the index $s$ is omitted).

\begin{proposition}\label{prop:G}
$G(T)$ is satisfiable if and only if some completion of $T$ has a weakly stable matching.
\end{proposition}

\begin{proof}
Given a completion $I$ and a weakly stable matching $M$ of it, define $x$ and $g$ as in the proof
of Proposition~\ref{prop:F}, let $o_{i,ab}$ be true exactly when $i$ ranks $a$ above $b$ in $I$,
and $y_{i,uw}$ exactly when $w$ is the partner of $i$ and $i$ ranks $w$ above $u$. All clauses
hold.

Conversely, take a satisfying assignment. For each agent $i$, the variables $o_{i,ab}$ define a
tournament on the agents of the next side, and the two clauses of (O) exclude both orientations of
every three-cycle; a tournament without three-cycles is a linear order. By (T) this order begins
with the top of $i$, in the given order. So the orders form a completion $I$ of $T$. As before,
(P) and (C) give a matching $M$. For a triple $(m,w,d)$ some $g$ is true by (B), say $g_{mw}$; by
(G$'$) either $w$ is the partner of $m$, or some $y_{m,ww'}$ is true, and then $w'$ is the partner
of $m$ and $m$ ranks $w'$ above $w$ in $I$. In both cases the triple does not block. Hence $M$ is
weakly stable in $I$.
\end{proof}

\paragraph{A reduced system for tops.} Let $T$ be a system of tops. Given a matching of a
completion of $T$, let $p(v)$ be the partner of agent $v$ if this partner is in the top of $v$,
and $p(v)=\mathrm{out}$ otherwise. Consider, for an arbitrary assignment $p$ with $p(v)$ in the
top of $v$ or equal to $\mathrm{out}$, the conditions
\begin{itemize}
\item[(I)] two agents of one side do not have the same value other than $\mathrm{out}$;
\item[(II)] if $p(v)=u$ and $p(u)=t$ (both different from $\mathrm{out}$), then $p(t)=v$ if $v$ is
in the top of $t$, and $p(t)=\mathrm{out}$ otherwise;
\item[(III)] there is no triple $(m,w,d)$, with $w$ in the top of $m$, $d$ in the top of $w$ and
$m$ in the top of $d$, such that for each of its three agents $v$, offered the agent $u$ by the
triple, $p(v)=\mathrm{out}$ or $p(v)$ stands below $u$ in the top of $v$.
\end{itemize}

\begin{proposition}\label{prop:red}
If no assignment satisfies (I), (II) and (III), then no completion of $T$ has a weakly stable
matching.
\end{proposition}

\begin{proof}
Let $M$ be a matching of a completion and $p$ the assignment defined from it. Distinct agents have
distinct partners, so (I) holds. If $v$ has partner $u$ and $u$ has partner $t$, then $(v,u,t)$ is
a triple of $M$ and the partner of $t$ is $v$, so (II) holds. If (III) fails for $(m,w,d)$, each
of the three agents is offered an agent of its top and has a partner that is lower in the top or
outside it, hence below the whole top; so all three strictly prefer the triple, and it blocks $M$.
\end{proof}

For a matching, the triples of (III) are exactly those that block in every completion; a
separately written reproduction (Section~\ref{sec:ver}) observed that, conversely, a matching with
no such triple is weakly stable in the completion that puts each agent's partner first among its
unlisted agents. We only use the direction of Proposition~\ref{prop:red}. For the tops of
Table~\ref{tab:inst} the system is small: $213$ values and $125$ triples in (III); for those of
Table~\ref{tab:inst13}, $180$ values and $88$ triples.

\section{Verification for sizes 13 to 19}\label{sec:ver}

The verification of the instance of size $7$ is described in
Section~\ref{sec:seven}; this section is that of versions 1.0 to 1.2.

All files and programs are in the folder \texttt{verification} of the accompanying package, whose
\texttt{README} gives one command per statement, with running times.

\paragraph{Refutations.} For $F(I_{13})$ ($1014$ variables, $11{,}063$ clauses) and $F(I_{14})$
($1176$ variables, $13{,}804$ \mbox{clauses}) three solvers,
CaDiCaL~1.5.3, Glucose~4.1 and MiniSat~2.2 as shipped with python-sat~\cite{pysat}, answer
``unsatisfiable''. Glucose and Lingeling were run with proof logging; each proof is a list of
clauses ending with the empty clause: $560$ and $754$ clauses for $I_{13}$, $578$ and $889$ for
$I_{14}$. A proof is accepted
when every clause of the list follows from the formula and the earlier clauses by unit propagation
alone (assume its literals false, propagate, reach a conflict); the formula is then unsatisfiable.
We check this with a small checker of our own, which contains no solver and propagates by repeated
passes over the clause list; it accepts the four proofs, and it rejects the second half of a proof
taken alone and a proof used against a satisfiable formula. The proofs are in the standard DRAT text format. The standard
checker for this format, drat-trim \cite{DRAT}, was \emph{not} run: it was not available on the
machine used. With Proposition~\ref{prop:F} this gives Theorems~A and~\ref{thm:inst}.

For $G(T)$ with the tops of Table~\ref{tab:inst13} and with those of Table~\ref{tab:inst} the
three solvers answer ``unsatisfiable'' and the proofs of Glucose are accepted by the checker
(sizes in Table~\ref{tab:ver}); with Proposition~\ref{prop:G} this gives Theorems~B
and~\ref{thm:struct}. For
$F(I_{15}),\dots,F(I_{19})$ and $F(J_{14})$ the three solvers answer ``unsatisfiable''
and the proofs of Glucose are
accepted (Table~\ref{tab:ver}); programs without solver confirm that each instance of the chain
is the previous one with one agent of each side deleted, and the comparisons of lists stated in
Proposition~C. This gives Proposition~\ref{prop:chain} and Proposition~C, except its last
sentence.

Theorems~B and~\ref{thm:struct} have a second certificate that does not use $G(T)$. Written as
clauses over its values, the system of Proposition~\ref{prop:red} has $1897$ clauses for the tops
of Table~\ref{tab:inst}, of which $125$ come from (III), and $1322$ clauses for those of
Table~\ref{tab:inst13}, of which $88$ come from (III); three solvers find both unsatisfiable, and
the proofs of Glucose are accepted by the checker (Table~\ref{tab:ver}). (The same system for our
rebuild of Lerner's structure of size $20$, with $207$ values and $94$ triples, is also
unsatisfiable.)

\begin{table}[!htb]
\centering\small
\begin{tabular}{lrrrl}
\toprule
formula & variables & clauses & proof clauses (Glucose 4) & checker\\
\midrule
\input{verification_rows} 
\bottomrule
\end{tabular}
\caption{Formulas and refutations. Every formula is also unsatisfiable according to CaDiCaL~1.5.3
and MiniSat~2.2.}\label{tab:ver}
\end{table}

\paragraph{Witnesses.} For Proposition~\ref{prop:min} and the last sentence of Proposition~C a
solver is used only to find, for each of the $2744+2197+2744$ smaller instances (and the
$2197+2197$ obtained from the two further instances of Section~\ref{sec:inst}) and each of the
$41+39$ shortened systems of tops, a matching (and a
completion); each matching is then tested against the definition by three strict comparisons per
triple. These statements do not depend on a solver or on the formulas.

\paragraph{Controls of the formula.} On $55$ pseudo-random instances of sizes $2$ to $5$, the
number of weakly stable matchings obtained by enumerating all $(n!)^2$ matchings with the
definition equals the number of models of $F$ restricted to the variables $x$ (and is at least
$1$, as it must be for $n\le5$). An instance of size $14$ obtained from $I_{15}$ by another
deletion is found to have a weakly stable matching, checked from the definition; the rebuilt
instance of Lerner of size $20$ is found to have none.

\paragraph{Reproduction by separately written programs.} Theorem~\ref{thm:inst} and, for each
instance of Proposition~\ref{prop:chain}, the absence of a weakly stable matching were reproduced
by two programs written separately from the ones above, starting from the definition, without
reading our programs; each has its own file reader and its own formula, validated against plain
enumeration on small instances. The second of them, written from the definition as printed in
\cite[formula (1)]{Lerner20}, also checks that each instance of the chain is the previous one with
three agents deleted, and it reproduced Theorem~\ref{thm:struct} and
Proposition~\ref{prop:min}(b), with its own formula for systems of tops and its own refutation
checker, using the solver Z3 in addition; its checker also accepts the nine refutation files of
the package for sizes $14$ to $19$. For Theorem~\ref{thm:struct} it does not use order
variables: it keeps the full matching constraints and adds one clause for each of the $125$
triples of condition (III); this formulation and ours were written separately and agree.
For size $13$: both programs reproduced Theorem~A, the second with two formulas, its own checked
refutation and Z3, and it reproduced Proposition~\ref{prop:min}(c) with its own program for
deletions. The second also reproduced Theorem~B and Proposition~\ref{prop:min}(d), with its own
formula for the tops of Table~\ref{tab:inst13} ($507$ variables, $8447$ clauses, of which $88$ for
triples), three solvers and Z3, and a refutation of its own accepted by its own checker; and both
programs find no weakly stable matching for the two further instances of Section~\ref{sec:inst}; the
isomorphism test reported there was made in the same separate check, by a program written for that
purpose. For $J_{14}$ of Proposition~C the second program was run in the separate check: no weakly stable
matching (three solvers, its own checked refutation, Z3); $J_{14}$ is $I_{15}$ with three agents
deleted; the comparison of the lists of $I_{13}$ with those of $J_{14}$ ($30$ and $9$, the
differences below the inherited tops, from its own reading of Lerner's figures); no isomorphism
with $I_{14}$; and a weakly stable matching for each of the $2744$ deletions. In addition, both
programs were run on the files added to the package for size $13$, for $J_{14}$ and for the
further instances while the package was put together; in these runs the checker of the second
program accepted the eight added refutation files. The isomorphism tests were repeated with a program of the package
(\texttt{check\_isomorphism.py}), with the same results.
Both
programs agree with the results above and are in the package (folder
\texttt{verification/independent}): the first as it was run, the second in a single-file form in
which it was run again on the files of the package. These reproductions were made with the same AI
system (see the last section) and may share blind spots with the original computation.

\section{Machine-checked proof for sizes 13 and 14}\label{sec:lean}

This section concerns the instances of sizes $13$ and $14$ only. The instance of size $7$ is not
yet in Lean.

The package contains two Lean~4 developments, one for each printed instance (folders
\texttt{lean} for size $14$ and \texttt{lean\_n13} for size $13$; core Lean, toolchain v4.33.1, no
library). The main theorem of the first is Theorem~\ref{thm:inst}:
\begin{quote}\small
\texttt{theorem no\_weakly\_stable\_matching ($\sigma$ $\tau$ : Fin 14 $\to$ Fin 14)}\\
\texttt{\ \ \ \ (h$\sigma$ : Bijective $\sigma$) (h$\tau$ : Bijective $\tau$) : $\exists$ m w d, Blocks $\sigma$ $\tau$ m w d}
\end{quote}
Here $\sigma(m)$ is the woman of man $m$, $\tau(w)$ the dog of woman $w$, the triples of the matching
are $(m,\sigma(m),\tau(\sigma(m)))$, and \texttt{Blocks} states the three strict preferences, the
rank of an agent in a list being its position. The same development proves
Theorem~\ref{thm:struct} in the form: for any three families of lists that begin with the tops of
Table~\ref{tab:inst}, every pair of bijections has a blocking triple. The second development
proves Theorems~A and~B in the same two forms, with \texttt{Fin 13}, the lists of $I_{13}$ and the
tops of Table~\ref{tab:inst13}; its statement file is that of the first with $14$ replaced by $13$
and the name of the namespace changed. The chain
(Proposition~\ref{prop:chain}), local minimality (Proposition~\ref{prop:min}) and Proposition~C
are not formalised.

\emph{How it is proved.} A formula is computed inside Lean from the tops: the matching
constraints and one clause for each triple of condition (III); $588$ variables and
$10{,}597$ clauses with $125$ triples for size $14$, $507$ variables and $8447$ clauses with $88$
triples for size $13$. Lean proves that every matching in which no triple is as in condition (III)
satisfies it (the analogue of Proposition~\ref{prop:red}), and proves sound a checker of
refutations by unit propagation. A refutation ($385$ steps for size $14$, $327$ for size $13$),
found outside Lean by a solver, is
then checked by evaluating that checker in the Lean kernel (\texttt{decide +kernel}); compiled
evaluation (\texttt{native\_decide}) is not used. The axioms reported are \texttt{propext},
\texttt{Classical.choice} and \texttt{Quot.sound}.

\emph{What a reader must trust.} The Lean kernel, including its arithmetic on large natural
numbers; the statement file (48 lines: the definitions of \texttt{rank}, \texttt{Bijective} and
\texttt{Blocks}); and the lists of the data file ($42$ for size $14$, $39$ for size $13$), which a
script compares with the source file of the table. For the form with tops, also the file of the
tops and the statement of ``begins with''. The solver, the formula and the refutation need not be
trusted.

\emph{Checks made.} Each development was built on the machine where it was written
(\texttt{lake build} after \texttt{lake clean}, about three minutes; the kernel check needs about
3~GB of memory for a few minutes). The checker shipped with the toolchain (\texttt{leanchecker},
the former \texttt{lean4checker}) was run on the compiled modules (\texttt{lake env leanchecker
Cyc3} and \texttt{lake env leanchecker Cyc3N13}): exit code $0$. It replays every declaration
through the kernel from the compiled files.
For size $14$, in a separate AI-assisted check, made without reading our programs, the statement files (the
definitions, the $42$ lists, the tops, the two theorems) were compared with
\cite[formula (1)]{Lerner20} and, by readers written for that purpose, with the instance and
structure files, and found faithful; the sources were copied without the build directory and
built again from scratch, with the same axioms reported for all four theorems; a search of the
sources found, outside comments, no \texttt{sorry}, \texttt{native\_decide}, \texttt{axiom}, \texttt{unsafe},
\texttt{implemented\_by} or \texttt{extern}; and \texttt{leanchecker} accepted all eight modules
of that build. For size $13$ the same check was made, without reading or running the scripts
that wrote the Lean sources: the statement file is, after the replacement of $13$ by $14$ and of
the name of the namespace, identical byte for byte to the one audited for size $14$; the $39$ lists
equal the instance file; the tops have $141$ entries, none is empty, each is a beginning of its
list, and they give $88$ triples; the build from a clean copy ended with exit code $0$ and the same
axioms for all four theorems; the same search of the sources found none of these words outside comments; and
\texttt{leanchecker} accepted the eight modules of that build.

\emph{Limits of these checks.} All builds were made on the same machine with the same toolchain.
\texttt{leanchecker} is the same kernel code and was run without the option \texttt{-{}-fresh}; no
independent kernel was run. The audit of the statement files was AI-assisted, with the same AI system as
the rest of this work; for size $14$ the audit of the statement for tops had less time than that
of the statement for the instance. The tops of Theorem~B were chosen by a script; the Lean theorem
does not say that they are the only or the smallest such system. Not yet peer reviewed.

\section{What is not established}

\begin{itemize}
\item \emph{A proof for a human reader.} The statements rest on computations. The formulas and
their correctness proofs are short (Section~\ref{sec:enc}); the refutations have several hundred
steps and were checked by programs only. The reduced system of Proposition~\ref{prop:red} is
small, but simple case analyses of it (fix the value of one agent, draw the forced consequences,
repeat) had more than $3000$ cases for each of five orders of the agents that we tried, for the
tops of either table (program
\texttt{case\_count.py} of the package); we did not find a short one. For $I_7$ the statement is a
finite check of $25{,}401{,}600$ matchings; we have no argument shorter than that check, and
no explanation of why the instance has no weakly stable matching.
\item \emph{A check of size $7$ that is independent of this work.} The Main Theorem rests on
programs written with the same AI system as the rest of this work: four separately written
enumerations, and formulas given to solvers with refutations given to checkers. They share no
code, but they may share blind spots. It is a computation, not a formal proof. The
statement is small enough to be checked by anyone from the $21$ printed lists with a program of a
few lines; no such outside check has been made yet.
\item \emph{A standard proof checker.} Outside Lean, the refutations were checked by our own
checker and by a second, separately written one, not by drat-trim. Inside Lean
(Section~\ref{sec:lean}) the checker is proved sound and run by the kernel, for
Theorems~A, B, \ref{thm:inst} and \ref{thm:struct} only; all builds of these developments were made on
one machine with one toolchain, and no independent kernel was run. For $I_7$ three refutations were
checked: one by each of these two checkers, and one by the LRAT checker of Lean's standard
library, run as a compiled program (Section~\ref{sec:seven}); drat-trim was not run. For Report~E
a refutation was checked for $23$ of the $24$ cases only.
\item \emph{Lean proofs of the other statements.} The chain (Proposition~\ref{prop:chain}),
local minimality (Proposition~\ref{prop:min}) and Proposition~C are not formalised; they rest on
the computations of Section~\ref{sec:ver}. The two further instances of size $13$ are not in Lean.
The Main Theorem and Proposition~D are not in Lean: there is no Lean proof for size $7$
yet. The check of one refutation by a checker that is proved sound in Lean
(Section~\ref{sec:seven}) is a run of a program, not a theorem about $I_7$ checked by the
kernel.
\item \emph{Size $6$.} Whether some instance of size $6$ has no weakly stable matching is open;
by the Main Theorem this is now the only size for which the question of the least size is
undecided. Proposition~D(b) is a statement about deletions from $I_7$ only. Report~E, on the
instances of size $6$ with an unsolvable instance of size $3$ at the top of nine lists, is the
report of a computation with one solver, confirmed by a second formulation for all $24$ of its
cases; it is not claimed. Outside the class of Report~E nothing is shown: an instance of size $6$ in which no three agents of each side have
such lists at the top is not excluded.
E.~Lerner informed us (personal communication, December 2026) of an unpublished result from a
draft of his paper: for sizes $6$ and $7$ every instance that contains two disjoint gadgets
of size $3$, each of which is an unsolvable instance with incomplete preference lists (two disjoint
cores, in the terms of Section~2, each with its lists at the top), has a weakly stable matching.
This rules out
one natural way of combining the known small unsolvable instances at these sizes; it does not
decide whether an instance of size $6$ or $7$ without a weakly stable matching exists. The proof
is his and is not reproduced or checked here.
The instance $I_7$ contains one such gadget, not two (Proposition~D(c)), so it is not in the
class to which his result applies.
\item \emph{Sizes $8$ to $12$.} Instances of these sizes without weakly stable matching follow
from $I_7$ by Proposition~F. They are not printed, and only the instances obtained by padding
$I_7$ once and twice were checked by computation. The search of Step~5 of
Section~\ref{sec:found}, aimed at size $12$ before $I_7$ was known, was stopped at a limit in
$1218$ of its $1241$ attempts and established nothing. These sizes do not matter for the least
size.
\item \emph{A system of tops for size $7$.} No statement of the kind of Theorems~B
and~\ref{thm:struct} is made for $I_7$. The $16$ core entries do not suffice
(Section~\ref{sec:seven}); which of the other entries can be left free was not computed.
\item \emph{Other instances of size $7$.} $I_7$ is the first instance at which the search stopped. The same search, run afterwards with
another unsolvable instance of size $3$ in place of Lerner's core, ended with a second instance of
size $7$ without weakly stable matching, not isomorphic to $I_7$; it is not printed, is not in the
package and is not among the claims of this note. We do not know how many instances of size $7$
without weakly stable matching there are, or whether some have no core at the top.
\item \emph{The smallest system of tops.} The $141$ and the $171$ entries are locally minimal for
the order used.
\item \emph{Novelty beyond a bounded search.} We found no instance of size below $20$ in:
\cite{Lerner20}, in its arXiv version (no version after January 2022) and in an author's revised
version of its journal article, where Theorem~2 and the sentence on sizes $6$ to $20$ are
unchanged; the works citing \cite{Lerner24,Lerner20,LL,LP} listed by OpenAlex on 29 November 2026
($42$ records, titles and available abstracts); the two papers \cite{CEGQ,CEQ}, read in the
publisher's version: \cite{CEGQ} reports experiments on generated instances of sizes $4$ to $130$
and no instance without weakly stable matching; \cite{CEQ} states that the smallest known instance
without weakly stable matching has size $90$ (pp.~141 and 150) and for that reason takes all its
unsatisfiable test instances from strong stability; web searches; and code and repository searches
on GitHub. Not searched: Google Scholar, MathSciNet, zbMATH, and the full texts of the citing
works. This search was made for sizes below $20$ when the instance of size $14$ was found; nothing
further was searched after the instance of size $13$ was found. On 2 December 2026, after $I_7$ was found, a further search was made in the separate reading
for any instance of size below $13$ and any claim about sizes $6$ to $12$: code, issue and
repository searches on GitHub; code searches inside six public repositories of formalised or
solved conjectures; arXiv, newest first (nothing on this problem after the last version of
\cite{Lerner20}, of January 2022); and OpenAlex for works since 2022 and for the works citing
\cite{Lerner20} and \cite{PP}. It found no public instance of size below $13$ and no public claim about sizes $6$ to $12$. Zenodo was queried, but only the first tenth of each result list could be
read, so its coverage is incomplete. Not searched: Google Scholar, MathSciNet, zbMATH, and the
full texts of the citing works. The texts of
\cite{Knuth,NH,ESS,BM,Lerner24} and the publisher's file of the journal
version of \cite{Lerner20} were not read, and \cite{BGJK} was consulted only for its definitions
and its Lemma~3: what is said about them in Section~1 is taken from
\cite{CEGQ,Lerner20,PP}, as indicated there, and their bibliographic data from the reference lists
of \cite{CEGQ} and of the revised version of \cite{Lerner20} and from Crossref.
\item \emph{The rebuild of Lerner's structure} was not compared with the author's own data. The
theorems of this paper do not depend on it; the statement of Proposition~C that the lists begin
with inherited tops, and the description of the instances in Section~\ref{sec:inst}, refer to the rebuild.
The core to which the nine beginnings of Proposition~D(c) are compared is the core of this
rebuild.
\end{itemize}

\section{How this work was carried out}

This work was carried out by the author with extensive use of the AI system Claude (Anthropic) and his own tool, Economic Modeling Studio (``The Studio''), \url{https://github.com/tatashbar/Economic-Modeling-Studio}, under the author's direction and step-by-step guidance. The author chose the problem, directed the
work at each stage, decided which results to pursue, set the standards of verification, and
required independent re-derivations, exact computations and adversarial readings before a claim
was kept. Under that direction the AI system was used to derive and check proofs, to write the
formal (Lean) proofs and the programs, to run the computations and to draft the text. The statements obtained by
computation were reproduced by separately written programs; these reproductions relied on the same AI system and
may therefore share blind spots. The author is responsible for the content and for any errors.
The results have not yet been peer reviewed.

\paragraph{Acknowledgement.} The author thanks Eduard Lerner for reading version~1.2 of the
note, for confirming that its Sections~1 and~2 describe his construction accurately (Section~2
of that version is Section~\ref{sec:inst} here), and for communicating the unpublished result
quoted in the list of what is not established.

\paragraph{Changes in version 1.2 (1 December 2026).} The item on sizes $6$ to $12$ in the list
of what is not established reports an unpublished result of E.~Lerner, and the acknowledgement is
new. No statement, proof, number, certificate or program has changed. Version~1.1 (30 November
2026) had changed only the wording of the section ``How this work was carried out''.

\paragraph{Changes in version 2.0 (3 December 2026).} New: the instance $I_7$ of
size $7$ with no weakly stable matching (Main Theorem, Table~\ref{tab:inst7}), so that the least
size is $6$ or $7$ in place of ``between $6$ and $13$''; Proposition~F (padding), by which
instances without weakly stable matching exist for every size from $7$ on; Proposition~D;
Report~E; Section~\ref{sec:seven}. The title has changed accordingly (versions 1.0 to 1.2: ``An instance of
size 13 \dots''), and the abstract and Section~1 are rewritten. The statements of versions 1.0 to
1.2 are kept with their names and numbers and are now in Section~\ref{sec:earlier}; the sections
after it are those of version 1.2 with new section numbers and titles, and a sentence at the head
of two of them. In the list of what is not
established, the item on sizes $6$ to $12$ is replaced by items on size $6$ and on sizes $8$ to
$12$, the paragraph on E.~Lerner's unpublished result is kept word for word with one sentence
added after it, and items on size $7$ are new. The acknowledgement now names the version that
E.~Lerner read. No statement, proof, number, certificate or program for sizes $13$ to $19$ has
changed. The section ``How this work was carried out'' is unchanged.

% Bibliographic data of Lerner24, of the journal version of Lerner20 and of the journal version of LL are from
% Crossref; those of BGJK, ESS, PP, Knuth, NH, BM as given in the reference list of CEGQ; the pages of LP as given
% in the reference list of the revised version of Lerner20. Texts of Knuth, NH, ESS, BM, Lerner24 (BGJK: definitions and Lemma 3 only) and the
% publisher's file of the journal version of Lerner20 were not read; CEGQ and CEQ were read in the publisher's
% version, Lerner20 in arXiv v3 and in an author's revised version of the journal article.

\end{document}

%% file: instance_table_n7.tex
\begin{tabular}{@{}r@{\ \ }l@{\quad}l@{}}
\multicolumn{3}{@{}l}{\textrm{\textit{Men (each list: women)}}}\\
0 & 2 & 1 \textbar\ 3 4 5 0 2 6\\
1 & 5 & 0 1 \textbar\ 3 4 5 6 2\\
2 & 8 & 0 2 \textbar\ 3 5 4 1 6\\
3 & f3 & 2 1 3 4 5 6 0\\
4 & f4 & 2 1 3 4 5 6 0\\
5 & f5 & 4 5 3 1 6 0 2\\
6 & f6 & 4 0 1 5 6 3 2\\
\end{tabular}
\par\smallskip
\begin{tabular}{@{}r@{\ \ }l@{\quad}l@{}}
\multicolumn{3}{@{}l}{\textrm{\textit{Women (each list: dogs)}}}\\
0 & 0 & 2 0 \textbar\ 3 5 4 1 6\\
1 & 3 & 1 2 \textbar\ 4 0 5 3 6\\
2 & 6 & 1 \textbar\ 2 4 3 5 6 0\\
3 & f3 & 0 3 5 1 6 4 2\\
4 & f4 & 0 3 4 5 6 1 2\\
5 & f5 & 4 3 0 5 6 1 2\\
6 & f6 & 4 3 5 2 1 6 0\\
\end{tabular}
\par\smallskip
\begin{tabular}{@{}r@{\ \ }l@{\quad}l@{}}
\multicolumn{3}{@{}l}{\textrm{\textit{Dogs (each list: men)}}}\\
0 & 7 & 2 \textbar\ 3 0 4 1 5 6\\
1 & 4 & 1 2 0 \textbar\ 5 6 4 3\\
2 & 1 & 0 1 \textbar\ 3 4 5 6 2\\
3 & f3 & 0 3 4 1 5 2 6\\
4 & f4 & 1 3 4 5 6 0 2\\
5 & f5 & 2 3 4 5 6 0 1\\
6 & f6 & 2 5 4 6 1 3 0\\
\end{tabular}

%% file: instance_table_n13.tex
\begin{tabular}{@{}r@{\ \ }l@{\quad}l@{}}
\multicolumn{3}{@{}l}{\textrm{\textit{Men (each list: women)}}}\\
0 & 0 & 0 2 3 4 1 \textbar\ 12 11 10 9 8 7 6 5\\
1 & 3 & 1 0 10 11 \textbar\ 12 9 8 7 6 5 4 3 2\\
2 & 6 & 1 10 11 \textbar\ 12 9 8 7 6 5 4 3 2 0\\
3 & e0 & 3 \textbar\ 4 12 11 10 2 9 8 7 6 5 1 0\\
4 & a1 & 0 5 3 \textbar\ 12 11 10 9 8 7 6 4 2 1\\
5 & b1 & 0 5 6 3 \textbar\ 12 11 10 9 8 7 2 4 1\\
6 & t1 & 5 6 3 \textbar\ 2 12 11 10 9 8 7 4 1 0\\
7 & c2 & 7 8 \textbar\ 12 11 10 9 6 5 4 3 2 1 0\\
8 & d2 & 7 8 9 \textbar\ 12 11 10 6 5 4 3 2 1 0\\
9 & b4 & 1 12 11 10 \textbar\ 9 8 7 6 5 4 3 2 0\\
10 & b7 & 2 12 11 10 \textbar\ 9 8 7 6 5 4 3 1 0\\
11 & c58 & 12 11 10 9 8 7 6 5 4 \textbar\ 3 2 1 0\\
12 & d58 & 12 11 10 9 8 7 6 5 4 \textbar\ 3 2 1 0\\
\end{tabular}
\par\smallskip
\begin{tabular}{@{}r@{\ \ }l@{\quad}l@{}}
\multicolumn{3}{@{}l}{\textrm{\textit{Women (each list: dogs)}}}\\
0 & 1 & 0 1 3 4 \textbar\ 12 11 10 9 8 7 6 5 2\\
1 & 4 & 1 2 0 7 8 \textbar\ 12 11 10 9 6 5 4 3\\
2 & 7 & 2 9 12 11 \textbar\ 10 4 8 7 6 5 3 1 0\\
3 & c0 & 1 12 11 10 2 9 \textbar\ 5 4 3 8 7 6 0\\
4 & d0 & 12 11 \textbar\ 10 9 8 7 6 5 4 3 2 1 0\\
5 & e1 & 3 4 \textbar\ 12 11 10 9 8 7 6 5 2 1 0\\
6 & s1 & 4 \textbar\ 12 11 10 9 8 7 6 5 3 2 1 0\\
7 & a2 & 0 5 \textbar\ 12 11 10 9 8 7 6 4 3 2 1\\
8 & b2 & 0 5 6 \textbar\ 12 11 10 9 8 7 4 3 2 1\\
9 & t2 & 5 6 \textbar\ 12 11 10 9 8 7 4 3 2 1 0\\
10 & c36 & 10 11 12 9 8 \textbar\ 7 6 5 4 3 2 1 0\\
11 & d36 & 10 12 11 \textbar\ 9 8 7 6 5 4 3 2 1 0\\
12 & b58 & 1 2 12 11 \textbar\ 10 9 8 7 6 5 4 3 0\\
\end{tabular}
\par\smallskip
\begin{tabular}{@{}r@{\ \ }l@{\quad}l@{}}
\multicolumn{3}{@{}l}{\textrm{\textit{Dogs (each list: men)}}}\\
0 & 2 & 1 7 8 \textbar\ 12 11 10 9 6 5 4 3 2 0\\
1 & 5 & 0 1 11 12 \textbar\ 10 9 8 7 6 5 4 3 2\\
2 & 8 & 0 2 11 12 \textbar\ 10 9 8 7 6 5 4 3 1\\
3 & c1 & 4 5 \textbar\ 12 11 10 9 8 7 6 3 2 1 0\\
4 & d1 & 4 5 6 \textbar\ 12 11 10 9 8 7 3 2 1 0\\
5 & e2 & 7 8 \textbar\ 12 11 6 10 9 5 4 3 2 1 0\\
6 & s2 & 8 \textbar\ 12 11 10 9 7 6 5 4 3 2 1 0\\
7 & c4 & 9 \textbar\ 12 11 10 8 7 6 5 4 3 2 1 0\\
8 & d4 & 9 \textbar\ 12 11 10 8 7 6 5 4 3 2 1 0\\
9 & c7 & 10 12 11 9 8 7 6 5 4 3 \textbar\ 2 1 0\\
10 & b36 & 1 2 12 11 10 9 \textbar\ 8 7 3 6 5 4 0\\
11 & f36 & 12 11 10 9 \textbar\ 8 7 6 5 4 3 2 1 0\\
12 & s58 & 12 11 10 \textbar\ 9 8 7 6 5 4 3 2 1 0\\
\end{tabular}

%% file: instance_table.tex
\begin{tabular}{@{}r@{\ \ }l@{\quad}l@{}}
\multicolumn{3}{@{}l}{\textrm{\textit{Men (each list: women)}}}\\
0 & 0 & 0 2 3 4 \textbar\ 13 12 11 10 9 8 7 6 5 1\\
1 & 3 & 1 0 10 11 \textbar\ 13 12 9 8 7 6 5 4 3 2\\
2 & 6 & 1 10 11 \textbar\ 13 12 9 8 7 6 5 4 3 2 0\\
3 & e0 &  \textbar\ 3 4 13 12 11 10 9 8 7 6 5 2 1 0\\
4 & a1 & 0 5 13 12 11 10 \textbar\ 9 8 7 6 4 3 2 1\\
5 & b1 & 0 5 6 13 12 11 10 \textbar\ 9 8 7 4 3 2 1\\
6 & t1 & 5 6 13 12 11 10 \textbar\ 9 8 7 4 3 2 1 0\\
7 & c2 & 7 8 13 12 11 10 9 \textbar\ 6 5 4 3 2 1 0\\
8 & d2 & 7 8 9 \textbar\ 13 12 11 10 6 5 4 3 2 1 0\\
9 & b4 & 1 13 12 11 10 \textbar\ 9 8 7 6 5 4 3 2 0\\
10 & t4 & 13 12 11 10 \textbar\ 9 8 7 6 5 4 3 2 1 0\\
11 & b7 & 2 \textbar\ 13 12 11 10 9 8 7 6 5 4 3 1 0\\
12 & c58 & 12 13 11 10 9 8 7 6 5 4 3 2 \textbar\ 1 0\\
13 & d58 & 12 13 11 10 9 8 7 6 5 4 3 \textbar\ 2 1 0\\
\end{tabular}
\par\smallskip
\begin{tabular}{@{}r@{\ \ }l@{\quad}l@{}}
\multicolumn{3}{@{}l}{\textrm{\textit{Women (each list: dogs)}}}\\
0 & 1 & 0 1 4 5 \textbar\ 13 12 11 10 9 8 7 6 3 2\\
1 & 4 & 1 2 0 8 9 \textbar\ 13 12 11 10 7 6 5 4 3\\
2 & 7 & 2 13 12 11 10 \textbar\ 9 8 7 6 5 4 3 1 0\\
3 & c0 & 3 13 \textbar\ 12 11 10 9 8 7 6 5 4 2 1 0\\
4 & d0 & 3 13 \textbar\ 12 11 10 9 8 7 6 5 4 2 1 0\\
5 & e1 & 4 5 \textbar\ 13 12 11 10 9 8 7 6 3 2 1 0\\
6 & s1 & 5 \textbar\ 13 12 11 10 9 8 7 6 4 3 2 1 0\\
7 & a2 & 0 \textbar\ 6 13 12 11 10 9 8 7 5 4 3 2 1\\
8 & b2 & 0 6 7 \textbar\ 13 12 11 10 9 8 5 4 3 2 1\\
9 & t2 & 6 7 \textbar\ 13 12 11 10 9 8 5 4 3 2 1 0\\
10 & c36 & 10 11 13 12 9 8 \textbar\ 7 6 5 4 3 2 1 0\\
11 & d36 & 10 13 12 11 9 8 \textbar\ 7 6 5 4 3 2 1 0\\
12 & b58 & 1 2 12 13 11 \textbar\ 10 9 8 7 6 5 4 3 0\\
13 & t58 & 12 13 11 \textbar\ 10 9 8 7 6 5 4 3 2 1 0\\
\end{tabular}
\par\smallskip
\begin{tabular}{@{}r@{\ \ }l@{\quad}l@{}}
\multicolumn{3}{@{}l}{\textrm{\textit{Dogs (each list: men)}}}\\
0 & 2 & 1 7 8 \textbar\ 13 12 11 10 9 6 5 4 3 2 0\\
1 & 5 & 0 1 12 13 \textbar\ 11 10 9 8 7 6 5 4 3 2\\
2 & 8 & 0 2 12 13 11 \textbar\ 10 9 8 7 6 5 4 3 1\\
3 & b0 & 0 \textbar\ 3 13 12 11 10 9 8 7 6 5 4 2 1\\
4 & c1 & 4 5 \textbar\ 13 12 11 10 9 8 7 6 3 2 1 0\\
5 & d1 & 4 5 6 \textbar\ 13 12 11 10 9 8 7 3 2 1 0\\
6 & e2 & 7 8 \textbar\ 13 12 11 10 9 6 5 4 3 2 1 0\\
7 & s2 & 8 \textbar\ 13 12 11 10 9 7 6 5 4 3 2 1 0\\
8 & c4 & 9 13 12 11 10 \textbar\ 8 7 6 5 4 3 2 1 0\\
9 & d4 & 9 10 \textbar\ 13 12 11 8 7 6 5 4 3 2 1 0\\
10 & b36 & 1 2 13 12 11 10 9 \textbar\ 8 7 6 5 4 3 0\\
11 & f36 & 13 12 11 10 9 8 7 6 5 4 \textbar\ 3 2 1 0\\
12 & e58 & 12 13 \textbar\ 11 10 9 8 7 6 5 4 3 2 1 0\\
13 & s58 & 13 12 11 10 \textbar\ 9 8 7 6 5 4 3 2 1 0\\
\end{tabular}

%% file: verification_rows.tex
$F(I_{13})$ & $1014$ & $11{,}063$ & $560$ & accepted\\
$G(T)$, tops of Table~\ref{tab:inst13} & $10{,}140$ & $46{,}960$ & $1181$ & accepted\\
reduced system, same tops & $180$ & $1322$ & $271$ & accepted\\
$F(I_{14})$ & $1176$ & $13{,}804$ & $578$ & accepted\\
$G(T)$, tops of Table~\ref{tab:inst} & $12{,}642$ & $61{,}480$ & $769$ & accepted\\
reduced system, same tops & $213$ & $1897$ & $383$ & accepted\\
$F(I_{15})$ & $1350$ & $16{,}965$ & $518$ & accepted\\
$F(I_{16})$ & $1536$ & $20{,}576$ & $1090$ & accepted\\
$F(I_{17})$ & $1734$ & $24{,}667$ & $1151$ & accepted\\
$F(I_{18})$ & $1944$ & $29{,}268$ & $1251$ & accepted\\
$F(I_{19})$ & $2166$ & $34{,}409$ & $1849$ & accepted\\
$F(J_{14})$ & $1176$ & $13{,}804$ & $929$ & accepted\\
$F$, second instance of size 13 & $1014$ & $11{,}063$ & $446$ & accepted\\
$F$, third instance of size 13 & $1014$ & $11{,}063$ & $737$ & accepted\\